\documentclass[10pt,conference]{IEEEtran}
\IEEEoverridecommandlockouts 
\usepackage{cite}
\usepackage{amsmath,amssymb,amsfonts}
\usepackage{graphicx}
\usepackage{textcomp}
\usepackage{xcolor}
\usepackage{booktabs}
\usepackage{tikz}
\usetikzlibrary{arrows.meta,positioning}
\usepackage{iftex}
\ifPDFTeX\else
  \usepackage{fontspec}
\fi

\newcommand{\nCases}{1{,}339}
\newcommand{\covTwo}{95.5\%}      
\newcommand{\covThree}{96.9\%}
\newcommand{\tplTwo}{47.8\%}      
\newcommand{\linTwo}{48.9\%}      
\newcommand{\linThree}{61.5\%}

\begin{document}

\title{Do We Need All the Logs? Trace-Guided Pruning for Scalable Microservice Root Cause Analysis}

\author{\IEEEauthorblockN{Ying Song}
\IEEEauthorblockA{\textit{University of Helsinki}\\
Helsinki, Finland \\
ying.song@helsinki.fi}
\and
\IEEEauthorblockN{Yuqing Wang\textsuperscript{*}\thanks{\textsuperscript{*}Corresponding author.}}
\IEEEauthorblockA{\textit{University of Helsinki}\\
Helsinki, Finland \\
yuqing.wang@helsinki.fi}
\and
\IEEEauthorblockN{Mika M\"{a}ntyl\"{a}}
\IEEEauthorblockA{\textit{University of Helsinki}\\
Helsinki, Finland \\
mika.mantyla@helsinki.fi}}

\maketitle

\begin{abstract}
Microservice incidents can generate large volumes of logs, but not all collected logs may be needed for diagnosis. While research on logging studies how to produce useful logs, we investigate which services' logs need to be analysed for a particular incident. We present a lightweight, training-free filter that uses distributed traces to select services before log parsing. Five trace signals, two of them propagation-aware, nominate suspicious services, and the filter retains their logs together with those of their immediate runtime neighbours. On \nCases{} failure cases in a 30-service benchmark, the filter removes approximately half of the raw log lines and log templates while retaining at least one labelled root-cause service in \covTwo{} of cases. Downstream causal-search runtime decreases by approximately 44\%, with no statistically detectable loss of diagnostic accuracy. The filter also outperforms random selection retaining the same number of services. Evaluation on four additional datasets shows that log reduction recurs across systems, although the fraction of cases whose root cause is retained varies. These results suggest that traces can complement their role as diagnostic evidence by guiding log selection before analysis.
\end{abstract}


\section{Introduction}
Microservice systems distribute application functionality across interacting services, each generating logs that record its execution. These logs accumulate rapidly: large-scale service systems generate logs at a rate of about 50\,GB, or 120 to 200 million lines, per hour~\cite{clouddiag}. Many multimodal RCA methods typically process all collected logs together with traces and metrics~\cite{deeptralog,eadro,nezha,mulan,famos}.

However, a fault can leave overlapping symptoms across modalities~\cite{diagfusion,nezha}. Analysing all available data can therefore introduce redundant evidence and unnecessary processing.

Prior work has studied how to produce useful logs, including where to place logging statements and what information to record~\cite{log20,lance}. Other research develops methods for extracting diagnostic evidence from logs~\cite{logos} or combining logs with traces and metrics~\cite{deeptralog,eadro,nezha,mulan,famos}. These efforts motivate a complementary question at the point of analysis: given the logs already collected, which services' logs need to be analysed for a particular incident? Selecting this input before parsing could reduce diagnostic work and exclude the interference of unrelated logs while preserving the evidence needed for root cause analysis (RCA).

Distributed traces already contain substantial diagnostic information: they record request paths, caller--callee relationships, call durations, and, when available, failure status. Trace-based methods use this information to rank suspicious services~\cite{microhecl,sage} or to classify abnormal traces into fault categories~\cite{trafaultdia}, but neither reduces the logs that are then parsed and analysed. We ask a different question:

\emph{Do we need to analyse all logs, or can traces safely exclude a substantial fraction before log analysis begins?}

The challenge is to reduce log volume without excluding the root cause or removing evidence needed for diagnosis. Trace anomalies do not necessarily identify the faulty service directly. A caller may be slow because it is waiting for a slow callee, and errors may propagate upstream along the call chain. Conversely, some faults produce no clear latency or status anomaly at their origin. Selecting only the most anomalous service can therefore discard useful logs, whereas retaining a broad neighbourhood can leave little data reduction.

Our core idea is to use distributed traces as a \emph{structural filter} before log analysis. Besides contributing evidence to the final diagnosis, traces determine which services' logs proceed to parsing and analysis. The filter can precede a downstream log-RCA method without changing its analysis procedure.

We evaluate whether such a filter keeps the root cause and sufficient evidence, alongside input reduction and downstream causal-search cost. Our main contributions are:
\begin{itemize}
\item We introduce a trace-guided filter that reduces the logs supplied to RCA before parsing, without requiring training or fault labels.
\item We show on the main benchmark that more than half of the raw log lines can be removed while a labelled root-cause service is retained in \covTwo{} of cases, and downstream causal-search cost falls without measurable accuracy loss.
\item We evaluate four additional datasets and show that the reduction recurs across systems, while identifying fault types and telemetry conditions under which the root cause is more often lost.
\end{itemize}

\section{Related Work}
\textbf{Log selection and reduction.} Once logs are collected, prior work reduces them in two senses. Compression reduces bytes: Logzip~\cite{logzip} extracts templates and parameters by iterative clustering and compresses the structured result; LogShrink~\cite{logshrink} splits messages into common and variable parts with longest-common-subsequence and entropy analysis and encodes them separately; CLP~\cite{clp} dictionary-encodes log types and variables and searches the compressed data directly. Every event still enters later analysis. Event selection reduces what is analysed: Onion~\cite{onion} clusters logs into cliques and contrasts incident and normal periods to isolate incident-indicating logs; LogCleaner~\cite{logcleaner} drops infrequent, misleading, and duplicated events with TF-IDF, mutual information, and clustering before anomaly detection. Both decide from the logs alone, neither per incident nor per service.
\textbf{Logging and instrumentation control.} A second line decides which logs exist. Errlog~\cite{errlog} inserts statements at generic error patterns found by static analysis; Log20~\cite{log20} places statements that best disambiguate execution paths under an overhead threshold, using path frequencies from production; LANCE~\cite{lance} generates position, level, and message with a T5 model. At run time, Log$^2$~\cite{log2} enforces a per-interval budget by discarding irrelevant log requests and emitting the most useful ones within budget, and LogReducer~\cite{logreducer} finds the few templates that dominate volume with eBPF probes and suppresses them in the kernel. Dynamic instrumentation works the other way: Pivot Tracing~\cite{pivottracing} installs tracepoints on demand and correlates events through propagated baggage; VAIF~\cite{vaif} decomposes the response-time variance of structurally identical requests along the critical path to choose which instrumentation to enable. These methods shape what is produced; we take the collected logs as given.

These approaches shrink bytes, select events from the logs' own statistics, or decide at generation time which logs exist. None decides, for a particular incident and from a second modality, which services' already-collected logs should enter analysis. That is the decision studied here: traces, which already encode the request path and where it degraded, select a service subset before any log is parsed. The filter is independent of the downstream RCA algorithm, and we evaluate the trade-off between retaining the root cause and reducing the logs, together with what the reduction buys downstream in cost and accuracy.

\section{Idea: Trace-Guided Log Pruning}
\label{sec:idea}
\begin{figure}[t]
\centering
\begin{tikzpicture}[font=\footnotesize, node distance=4mm and 3.5mm,
  box/.style={draw, rounded corners=1.5pt, align=center, inner sep=2.5pt, minimum height=7mm},
  arr/.style={-{Stealth[length=1.6mm]}, semithick}]
\node[box] (tr) {Traces};
\node[box, right=of tr] (sig) {Five trace\\signals};
\node[box, right=of sig] (seed) {Union seeds ($K{=}2$)\\+ 1-hop neighbours};
\node[box, below=7mm of tr] (logs) {All logs\\(100\%)};
\node[box, below=7mm of seed, fill=black!8] (filt) {Service filter};
\node[box, right=9mm of filt] (rca) {Log\\RCA};
\draw[arr] (tr) -- (sig); \draw[arr] (sig) -- (seed);
\draw[arr] (seed) -- node[right, font=\scriptsize] {selected services} (filt);
\draw[arr] (logs) -- (filt);
\draw[arr] (filt) -- node[above, font=\scriptsize] {$\approx$49\%} (rca);
\end{tikzpicture}
\caption{Trace-guided log pruning. Traces select a small set of services; only their logs reach the downstream log analysis.}
\label{fig:pipeline}
\end{figure}
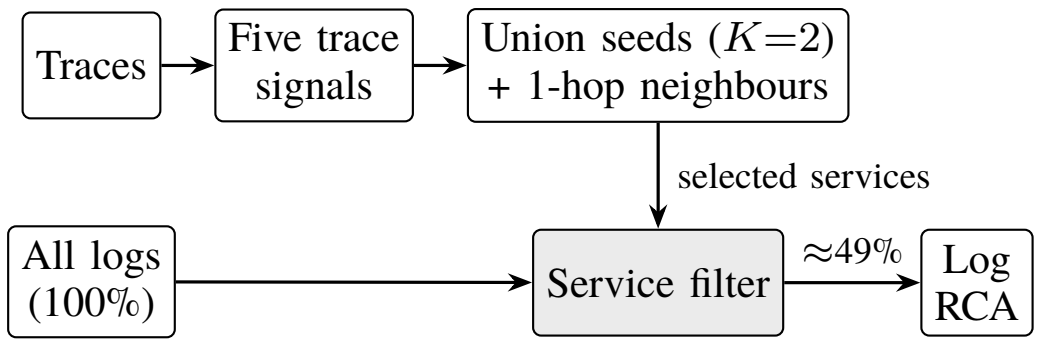

\textbf{Overview and objective.} Fig.~\ref{fig:pipeline} illustrates the workflow. Given an incident window containing a normal period followed by an abnormal period, we use distributed traces to select services whose logs proceed to parsing and downstream RCA. Let $S$ denote the system's services and $L_s$ the incident log lines emitted by service $s$. The filter selects a subset $R \subseteq S$ and retains $\bigcup_{s \in R} L_s$, balancing root-cause preservation against input reduction.

\textbf{Runtime graph.} We construct a directed graph $G$ over $S$ from the requests observed in the incident window. Nodes represent services, and an edge connects a caller to a callee when a span and its parent belong to different services. For tracing formats that represent an outgoing call with a client-side span, we attribute that span to the corresponding callee. Rebuilding the graph for each incident makes the neighbourhood reflect the request paths actually exercised, rather than a static deployment topology.

\textbf{Signals.} For each service, we compare the abnormal period with the normal period using five signals: (i) latency, measured by a robust $z$-score of the median span duration (the median shift in units of the normal period's median absolute deviation); (ii) \emph{exclusive latency}, measured in the same way after subtracting time spent in downstream calls; (iii) the increase in error rate; (iv) the increase in \emph{error origins}, defined as spans that fail although none of their downstream calls fail; and (v) \emph{count drop}, the decrease in span count relative to the overall change in request volume. Each signal is truncated at zero and normalised by its largest value among the services of the incident. Total latency and error rate can reflect symptoms propagated from a faulty callee; the two propagation-aware signals, exclusive latency and error origins, separate these symptoms from local anomalies. Count drop captures missing requests that may produce neither a long-running span nor an explicit error.

\textbf{Selection and filtering.} To preserve complementary hypotheses, each signal nominates its highest-scoring service instead of being collapsed into a single selection score. We process the nominations in a fixed order---exclusive latency, error rate, latency, error origin, and count drop---discard duplicates, and retain the first $K$ distinct services as the seed set $U$; we call this \emph{union seeding}. We then expand $U$ over $G$, defining $R$ as the services within distance $h$ of some seed in $U$, where distance is the shortest-path length with edges traversable in either direction. The default configuration, $K{=}2$ and $h{=}1$, retains two seeds and their immediate callers and callees. Expansion provides a safety margin because the strongest trace anomaly may occur one call away from the fault. Only logs emitted by services in $R$ proceed to parsing. The filter requires no log-template extraction, training, fault labels, or metric data; its selection parameters are $K$ and $h$.

\textbf{Reference diagnosis.} The filter is independent of the downstream log-RCA algorithm; we use a reference causal-analysis pipeline to evaluate whether the retained logs remain sufficient for diagnosis. Each request becomes a sample whose features count the log templates it emits at each service. The entry endpoint is included as a fixed effect, and request latency or failure is used as the outcome. Candidate causes are scored with a simplified re-implementation of the LOGos~\cite{logos} scoring step, sparse regression followed by per-variable significance assessment; this score is the log evidence used in the final ranking. The PC algorithm~\cite{pc,causallearn} is then run on the retained variables as the causal-discovery stage of the pipeline. It is the step whose cost grows fastest with the number of variables, and we report it as a separately measured causal-search workload; its output does not enter the final ranking. Candidate selection prioritises recall, while final ranking combines trace and log evidence: a service's ranking score equals its normalised trace prior, the sum of its five normalised signals, multiplied by $0.5$ plus its normalised service-level log evidence. The latter is the strongest significance value, $-\log_{10} p$, among that service's variables, normalised within the incident.

\section{Emerging Results}
\textbf{Experimental setup.} We evaluate the filter on five datasets comprising 1{,}592 failure cases. The main benchmark, provided by Fang et al.~\cite{rcabench}, contains 30 TrainTicket~\cite{trainticket} services and 24 fault types grouped into HTTP, infrastructure, network, and code faults. We use its \nCases{} cases not marked invalid by the benchmark authors. Each case provides four minutes of normal and four minutes of abnormal telemetry, with a median of 107{,}000 log lines and 214 Drain~\cite{drain} templates. Four additional datasets contribute 253 cases: RCAEval's~\cite{rcaeval} RE2-TT, RE2-OB, and RE3-OB, and the industrial Mall dataset used by FAMOS~\cite{famos}. We use the main benchmark for detailed pruning and downstream diagnosis experiments, and the additional datasets to assess whether the trade-off between retaining the root cause and reducing logs recurs across systems.

The default configuration selects two seeds and expands their one-hop neighbourhood. We also examine three seeds and two-hop expansion. A case is \emph{covered} if the retained services include at least one labelled root cause, and \emph{root-cause coverage} is the fraction of covered cases, i.e., how often pruning keeps the root cause. We additionally measure retention of every labelled service because 75\% of main-benchmark cases label both ends of a faulty call. Input reduction is measured by the fractions of services, raw log lines, and log templates retained.

For downstream evaluation, we compare the reference pipeline of Section~\ref{sec:idea} using traces alone, all logs, trace-guided logs, and randomly selected logs. The random baseline retains the same number of services as our filter in each case, with results averaged over five draws. We report service-level Top-1, Top-3, and mean reciprocal rank (MRR), with any labelled service counting as a hit. We use paired Wilcoxon tests and bootstrap confidence intervals to assess accuracy differences. Computational measurements cover the number of conditional-independence tests performed by PC, the unit of work of constraint-based causal discovery whose count grows combinatorially with the number of variables, together with PC runtime and log-variable scoring time; filtering overhead and log-parsing savings are excluded.

We also compare the default selection with a maximum-score alternative using only latency, error rate, and count drop; remove trace evidence from final ranking; and explore re-admitting services based on novel log templates or resource-metric anomalies.

\subsection{How much log data can be removed while retaining the root cause?}
Table~\ref{tab:prune} summarises the coverage--reduction trade-off. With the default configuration, $K{=}2$ and $h{=}1$ (left column), the filter retains \linTwo{} of raw log lines, \tplTwo{} of log templates, and 37.8\% of services while covering \covTwo{} of cases. Every labelled root-cause service is retained in 74.2\% of cases. Increasing the seed count to three raises coverage to \covThree{} and all-label retention to 80.2\%, but retains \linThree{} of both log lines and templates. Two-hop expansion retains over 90\% of templates. Two seeds and one hop are therefore the default.

\begin{table}[t]
\caption{Reduction versus safety on \nCases{} cases ($h{=}1$)}
\label{tab:prune}
\centering
\begin{tabular}{lcc}
\toprule
 & $K{=}2$ (default) & $K{=}3$ \\
\midrule
Root-cause coverage & \textbf{0.955} & 0.969 \\
All labelled services retained & 0.742 & 0.802 \\
Raw log lines retained & \textbf{0.489} & 0.615 \\
Log templates retained & 0.478 & 0.615 \\
Services retained & 0.378 & 0.509 \\
\bottomrule
\end{tabular}
\end{table}

Replacing union seeding and the two propagation-aware signals with the maximum-score alternative reduces coverage to 88.6\%, including a decline from 94.1\% to 83.4\% for infrastructure faults. It also retains fewer templates (41.6\%), so the comparison is not at equal input budget.

Of the 60 uncovered cases, 30 contain a root-cause log template absent from the normal period. Re-admitting services containing such templates recovers coverage for these cases but does not improve final accuracy. Resource-metric-based re-admission recovers no cases in a 60-case sample.

\subsection{Do the retained logs remain sufficient for diagnosis?}
Table~\ref{tab:rca} reports downstream diagnosis and causal-search cost. Adding all logs to trace evidence raises Top-1 accuracy from 0.421 to 0.530 and Top-3 from 0.679 to 0.798. Trace-guided filtering achieves Top-1 of 0.536, Top-3 of 0.807, and MRR of 0.685. The paired Top-1 comparison gives $p{=}0.36$, with a bootstrap 95\% confidence interval of $[-0.8,+2.1]$ percentage points for the difference. We therefore detect no accuracy loss, without establishing equivalence or an improvement.

\begin{table}[t]
\caption{Downstream RCA on \nCases{} cases (service-level ranking)}
\label{tab:rca}
\centering
\setlength{\tabcolsep}{3.2pt}
\begin{tabular}{lcccrc}
\toprule
Logs analysed & Top-1 & Top-3 & MRR & Indep.\ tests & PC time \\[-1pt]
 & & & & \multicolumn{2}{c}{\footnotesize (causal-search cost)} \\
\midrule
None (trace only) & 0.421 & 0.679 & 0.587 & -- & -- \\
All logs & 0.530 & 0.798 & 0.678 & 17{,}457 & 1.40\,s \\
Random-$K$ & 0.469 & 0.740 & 0.627 & 6{,}743 & 0.54\,s \\
Trace-guided (ours) & \textbf{0.536} & \textbf{0.807} & \textbf{0.685} & 10{,}087 & 0.79\,s \\
\bottomrule
\end{tabular}
\end{table}

Log-variable scoring, which supplies evidence to final ranking, decreases from 0.71 to 0.33 seconds per case. Separately, PC runtime decreases from 1.40 to 0.79 seconds, approximately 44\%, while the number of independence tests decreases from 17{,}457 to 10{,}087, approximately 42\%. Since PC output does not contribute to final ranking, these measurements quantify a separate causal-search workload.
Random selection achieves Top-1 of 0.469 and Top-3 of 0.740, both 6.7 percentage points below trace-guided filtering, with $p{<}10^{-7}$. Without trace evidence in final ranking, filtered logs achieve Top-3 of 0.575 versus 0.470 with all logs, consistent with reduced interference from unrelated variables.

\begin{table}[t]
\caption{Results by fault group ($K{=}2$, $h{=}1$)}
\label{tab:group}
\centering
\setlength{\tabcolsep}{3.5pt}
\begin{tabular}{lrccccc}
\toprule
 & & & Log lines & \multicolumn{3}{c}{Top-1 with logs analysed} \\
\cmidrule(lr){5-7}
Fault group & Cases & Coverage & retained & None & All & Ours \\
\midrule
HTTP & 773 & 0.984 & 0.536 & 0.301 & 0.499 & 0.498 \\
Infrastructure & 271 & 0.941 & 0.432 & 0.524 & 0.494 & 0.528 \\
Network & 232 & 0.914 & 0.415 & 0.733 & 0.672 & 0.668 \\
Code & 63 & 0.810 & 0.419 & 0.302 & 0.524 & 0.556 \\
\bottomrule
\end{tabular}
\end{table}

Table~\ref{tab:group} shows variation by fault group. Logs substantially improve HTTP and code-fault diagnosis, whereas adding all logs lowers network-fault Top-1 from 0.733 to 0.672; filtering yields a similar 0.668. Coverage ranges from 98.4\% for HTTP faults to 81.0\% for code faults. Code faults expose a key limitation: their logs can be diagnostically useful even when their origin produces no clear trace anomaly.

\subsection{How consistently does the coverage--reduction trade-off hold across systems?}
Table~\ref{tab:cross} reports results on the four additional datasets. With the same $K{=}2$, $h{=}1$ configuration, template retention ranges from 37.3\% to 53.9\%, raw-log retention from 44.6\% to 60.1\%, and coverage from 81.4\% to 100\%; the second TrainTicket deployment, RE2-TT, reaches 85.6\% coverage at 44.6\% log retention.

\begin{figure}[t]
\centering
\includegraphics[width=0.95\columnwidth]{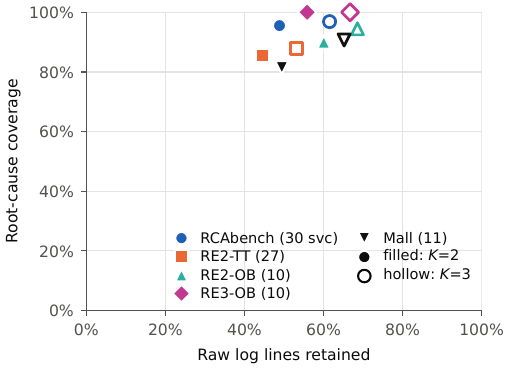}
\caption{Safety versus reduction on five datasets (number of services in parentheses). Filled markers: $K{=}2$; hollow markers: $K{=}3$.}
\label{fig:cross}
\end{figure}

\begin{table}[t]
\caption{The same filter on four further datasets ($K{=}2$, $h{=}1$; TT: TrainTicket, OB: Online Boutique)}
\label{tab:cross}
\centering
\setlength{\tabcolsep}{3.5pt}
\begin{tabular}{lrrccc}
\toprule
 & & & Root-cause & Templates & Log lines \\
Dataset & Services & Cases & coverage & retained & retained \\
\midrule
RE2-TT & 27 & 90 & 0.856 & 0.373 & 0.446 \\
RE2-OB & 10 & 90 & 0.900 & 0.539 & 0.601 \\
RE3-OB & 10 & 30 & 1.000 & 0.475 & 0.558 \\
Mall & 11 & 43 & 0.814 & 0.473 & 0.494 \\
\bottomrule
\end{tabular}
\end{table}

Fig.~\ref{fig:cross} compares the trade-off across all five datasets. Increasing the seed count to three consistently retains more logs, but coverage gains vary; RE3-OB already has complete coverage with two seeds. Log reduction thus recurs across systems, but the main benchmark's \covTwo{} coverage is not a general guarantee.
\section{Implications and Limitations}
\textbf{Implications.} Half of the logs could be ignored without measurable effect on diagnosis, and the log analysis itself became more accurate on the remainder: collecting everything may be right, but analysing everything is not. Traces are useful not only as evidence to fuse but as a prior that decides where log analysis looks; the two roles compose, since the final ranking still uses the trace prior.

\textbf{Preconditions.} The filter assumes that spans carry an error status, that traces are complete across services, and that a normal period precedes the fault within the same run. Where these fail it degrades sharply: on a TrainTicket suite whose spans have no status codes~\cite{rcaeval} coverage drops to 57\%, and on a dataset with fragmented traces and separately recorded baselines~\cite{anomod} to below 45\%. An operator can check these telemetry properties before enabling a filter.

\textbf{Threats.} All faults are injected and the largest system has 30 services, so absolute savings are small at this scale; the argument rests on the ratio. The downstream analysis is a single causal pipeline. The measured savings cover causal search only; the cost of the filter itself and the savings in log parsing are not yet included.

\section{Future Plans}
\textbf{Net benefit at scale.} The argument for pruning strengthens with system size, but our largest system has 30 services. We will evaluate on service graphs with hundreds of nodes and on production-volume log streams, where the filter precedes ingestion and parsing, and measure end-to-end diagnosis latency and resource cost, including the cost of the filter itself.

\textbf{Incident-adaptive pruning.} A fixed $K$ and $h$ misses silent code-level faults. We will choose them per incident from the agreement among the trace signals, and learn when an incident should fall back to analysing all logs.

\textbf{Incomplete traces and other downstream analyses.} We will study pruning under sampled or partial traces, missing span status, uninstrumented dependencies, and baselines taken from historical rather than same-run windows. Nothing in the filter is specific to causal log analysis; we will place it in front of statistical, deep-learning, and LLM-based log RCA, including analyses in which causal discovery itself produces the ranking, and test whether accuracy is preserved and the advantage over random selection holds. Deep-learning analyses that embed every log event are a natural target, since embedding generation is costly on CPUs~\cite{semlogrep}; the runnable log anomaly detection tools catalogued in a recent rapid review~\cite{rapidreview} offer further candidates. We will release the filter, the per-case results for all 1{,}592 failures, and the analysis scripts.

\section*{Acknowledgment}
This work is supported by FAST, the Finnish Software Engineering Doctoral Research Network, funded by the Ministry of Education and Culture, Finland.

\end{document}